\documentclass[journal]{IEEEtran}
\usepackage[T1]{fontenc}
\usepackage{graphicx}
\usepackage{booktabs}
\usepackage{array}
\usepackage{xcolor}
\usepackage{url}
\usepackage[hidelinks]{hyperref}

\expandafter\def\expandafter\UrlBreaks\expandafter{\UrlBreaks\do\a\do\b\do\c\do\d\do\e\do\f\do\g\do\h\do\i\do\j\do\k\do\l\do\m\do\n\do\o\do\p\do\q\do\r\do\s\do\t\do\u\do\v\do\w\do\x\do\y\do\z}

\begin{document}


\title{Can You Track Your Post-Quantum Migration?\\
Lessons from a Ground-Truth Testbed for PQC Readiness Tools}

\author{\IEEEauthorblockN{Ferhat Ozgur Catak\(^1\),~\IEEEmembership{Senior~Member,~IEEE},  Murat Kuzlu\(^2\),~\IEEEmembership{Senior~Member,~IEEE}} \\
\IEEEauthorblockA{
\textit{\(^1\)Department of Electrical Engineering and Computer Science, University of Stavanger}, Rogaland,
Norway\\
\textit{\(^2\)Department of Engineering Technology, Old Dominion University}, Norfolk, VA, USA\\
}}

\maketitle
\begin{abstract}
In recent years, organizations have widely used assessment tools and cryptographic inventories to track their migration to post-quantum cryptography (PQC). This study aims to investigate and evaluate well-known assessment tools on an open testbed of 16 TLS, SSH, and MQTT server configurations with 108 predefined properties. It also measured the default key exchange of client applications along with merged network, certificate, and source-code scans into a Cryptography Bill of Materials (CBOM). Results indicated that several tools did not report supported post-quantum groups, especially on servers with NIST-curve hybrid groups, pure ML-KEM groups, or an ML-DSA certificate. While 13 of the 16 services support post-quantum key exchange, no post-quantum algorithms were identified among the 66 algorithm entries in the combined inventory of 112 assets. This suggests that organizations relying only on assessment reports or cryptographic inventories may underestimate their progress toward post-quantum migration. This study also discusses the implications for network operators and makes the testbed along with the experimental results publicly available.
\end{abstract}


\section{Introduction}

A large quantum computer would break the public-key algorithms used by almost every network protocol. This makes current cryptographic methods vulnerable to a massive threat to the security of sensitive data and communication; i.e., encrypted traffic can be recorded now and decrypted later. Therefore, the key exchange of long-lived confidential traffic has to be post-quantum well before such a computer exists~\cite{mosca2018}. National Institute of Standards and Technology (NIST) published its primary post-quantum standard, called Module-Lattice-Based Key-Encapsulation Mechanism (ML-KEM) for key establishment and Module-Lattice-Based Digital Signature Algorithm (ML-DSA) for signatures in
2024. Under NIST standards and guidelines,
quantum-vulnerable public-key algorithms are to be deprecated after 2030 and disallowed after
2035 ~\cite{fips203,nistir8547, fips204}. In addition, governments, political and economic unions, and standards bodies have published guidelines for  Post-Quantum Cryptography (PQC) migration roadmaps on timelines, priority sectors, and deployment strategies \cite{el2026institutional}. National Security Agency (NSA) recently released an advisory regarding immediate transition to Post-Quantum Cryptography, particularly for national security systems\footnote{\url{https://www.nsa.gov/Press-Room/Press-Releases-Statements/Press-Release-View/Article/4662430/nsa-advises-immediate-transition-to-post-quantum-cryptography-to-protect-nation/}, accessed on Dec.~12, 2026.}. In addition, the European Union (EU) post-quantum roadmap calls for Member States to begin the transition to post-quantum cryptography by the end of 2026, to migrate high-risk use cases by 2030 and medium-risk use cases by 2035~\cite{euroadmap}. These plans begin with cryptographic discovery by finding where and how quantum-vulnerable
public-key algorithms can be used. NIST's practice guide on discovery tests tools ~\cite{nist180038b} is utilized for this
task. For network services, discovery primarily uses scanners connected to an endpoint and reports whether it supports post-quantum key exchange, and inventory tools, which produce a
CBOM (Cryptographic Bill of Materials)~\cite{cyclonedx}. Organizations use these reports to decide which systems are considered migrated and what auditors see. 

In the literature, migrating to PQC has been discussed by several research groups in recent years. The authors in~\cite{10417052} proposed a PQC migration framework along with guidelines for a smooth transition.  The study uses existing organizational inventories to identify and evaluate their cryptographic assets in terms of security dependencies and vulnerabilities. It also highlighted challenges in maintaining accurate cryptographic inventories, including limited visibility, system complexity, and evolving cryptographic standards. Recent studies have measured post-quantum Transport Layer Security (TLS) on public Internet services. The study ~\cite{wickramasinghe2026} provides results by measuring one million HTTPS domains from 11 vantage points. Among the 684,494 domains observed in all three rounds (1) July 2025, (2) November 2025, and (3) March 2026, the share negotiating X25519MLKEM768 by default rose from 31.3\% in July 2025 to 49.2\% in March 2026. X25519MLKEM768 is a hybrid key exchange mechanism, combining a classical key exchange algorithm (X25519) with a post-quantum key encapsulation mechanism (ML-KEM-768) \cite{raj2025hybrid}. The study ~\cite{nothingbreaks} showed that the grades and exit codes reported by auditors to automation systems remained the same when hybrid key exchange was removed. It also indicated that some tools failed to detect ML-KEM. 

This study proposes the PQC Readiness Lab, aiming to investigate two main concerns in PQC migration: (1) whether existing assessment tools can properly report the cryptographic properties of services with known configurations, and (2) whether these properties are listed in the resulting inventory. The testbed with its tool adapters and the experimental results are publicly available\footnote{\url{https://github.com/ocatak/pqc-readiness-lab}, accessed on Dec.~10 2026.}.

\section{What Post-Quantum Readiness Means}
Assessing post-quantum readiness requires additional checks of key exchange and authentication. Therefore, this study focuses on key exchange, which record-now-decrypt-later attacks target, and treats certificates separately.

\subsection{TLS Key Exchange}
In TLS~1.3, the client lists its supported key-exchange groups and sends a set of key shares to these groups, and then the server chooses one of them. TLS~1.3 supports post-quantum key establishment through additional groups. RFC~10024 standardizes X25519MLKEM768 along with SecP256r1MLKEM768 and SecP384r1MLKEM1024~\cite{tlshybrid}, which provides alternative environments requiring NIST-approved elliptic curves. Groups with ML-KEM alone, without a classical component, are specified in a separate IETF document~\cite{tlsmlkem}. If the server selects a supported group for which the client sent no key share, it replies with a HelloRetryRequest (HRR), and the handshake needs an extra round trip~\cite{rfc8446}.

\subsection{Certificates and SSH}

It is recommended that key exchange and authentication be migrated separately. Almost all certificates still use either RSA or ECDSA. ML-DSA certificates can already be issued, but most TLS libraries cannot verify them. In SSH, OpenSSH made the sntrup761x25519 hybrid and the ML-KEM hybrid mlkem768x25519-sha256 available in versions~9.0 and ~10.0, respectively. 

\subsection{Four Questions for assessing PQC migration}
This study aims to answer the following four questions related to server, accuracy, compatibility, and inventory when assessing PQC migration.

\begin{itemize}
\item \emph{Server capability:} Can the service negotiate post-quantum key exchange with a client offering (Section III)? 
\item \emph{Assessment accuracy:} Do assessment tools report the capability correctly (Section~IV)?
\item \emph{Client compatibility:} Do the clients connected offer post-quantum key exchange by default (Section~V)?
\item \emph{Inventory completeness:} Do organizations properly check their systems and record the results in their inventories (Section~VI)?
\end{itemize}



\section{The PQC Readiness Lab}

\begin{figure*}[t]
\centering
\includegraphics[width=0.85\textwidth]{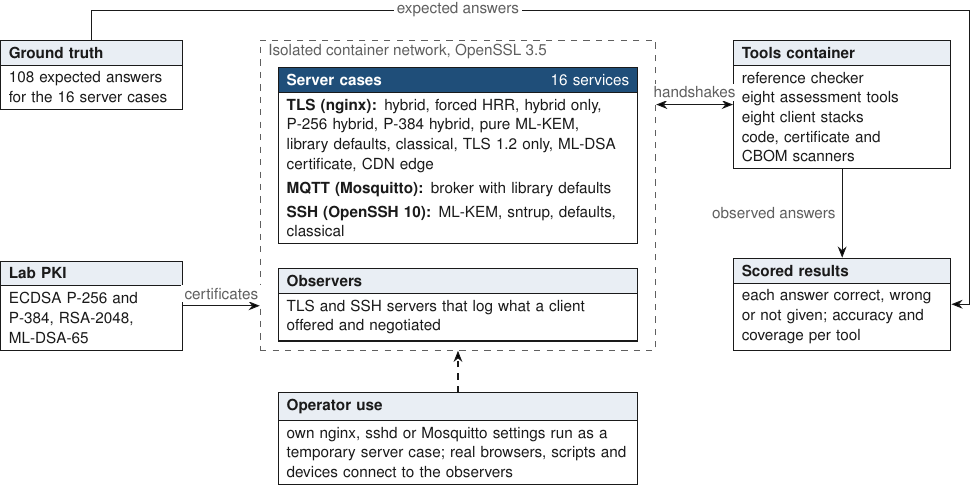}
\caption{Architecture of the PQC readiness lab.}
\label{fig:arch}
\end{figure*}

\subsection{Design}
Figure~\ref{fig:arch} shows the PQC readiness lab architecture. The 16 server cases run on an isolated container
network; every answer of a tool is compared with the expected answers. Operators can add their own
server settings as temporary cases and connect real clients to the observers. The proposed testbed is designed with four main requirements, as follows:
\begin{enumerate}
\item Every service is configured so that the expected result for each property is known before any tool runs
\item All containers share an internal network without internet access or ports. This allows tools to run freely within the isolated environment. 
\item All tools built from source or installed from package registries are pinned to specific versions or commits. Nmap, sslscan, and server software are installed using Debian 13 packages. 
\item Each result file records the exact version of every component. A new tool can be added by writing a simple adapter that maps its output to the lab's assessment questions.
\end{enumerate}


\begin{table}[t]
\caption{Server configurations and their test descriptions}
\label{tab:cases}
\centering\footnotesize
\setlength{\tabcolsep}{4pt}
\begin{tabular}{@{}l>{\raggedright\arraybackslash}p{0.62\columnwidth}@{}}
\toprule
Case & Test description \\
\midrule
\multicolumn{2}{@{}l}{\emph{\textbf{Hybrid TLS}}} \\
tls-hybrid & Supports X25519MLKEM768 alongside classical groups \\
tls-hybrid-hrr & Requests the hybrid group through an HRR \\
tls-hybrid-only & Supports only hybrid key exchange \\
\multicolumn{2}{@{}l}{\emph{\textbf{Other post-quantum groups}}} \\
tls-nist-hybrid & Uses P-256 + ML-KEM-768 with an RSA-2048 certificate \\
tls-cnsa & Uses TLS 1.3 only with P-384 + ML-KEM-1024 and ECDSA P-384 \\
tls-pure-mlkem & Supports ML-KEM-1024 and ML-KEM-768 without classical components \\
\multicolumn{2}{@{}l}{\emph{\textbf{Deployment scenarios}}} \\
tls-default & Uses the default groups provided by the TLS library \\
cdn-edge & Uses hybrid key exchange at the edge and TLS 1.2 to the origin \\
mqtt-broker & Runs Mosquitto MQTT over TLS with library defaults \\
\multicolumn{2}{@{}l}{\emph{\textbf{Post-quantum signatures}}} \\
tls-mldsa & Uses an ML-DSA-65 certificate chain \\
\multicolumn{2}{@{}l}{\emph{\textbf{Classical configurations}}} \\
tls-classical & Supports TLS 1.3 with classical groups only \\
tls-legacy12 & Supports TLS 1.2 only \\
\multicolumn{2}{@{}l}{\emph{\textbf{SSH}}} \\
ssh-mlkem, -sntrup & Supports only ML-KEM or NTRU Prime hybrid key exchange, respectively \\
ssh-default, -classical & Uses distribution defaults or classical key exchange only, respectively \\
\bottomrule
\end{tabular}
\end{table}


\subsection{Server Cases}
Table~\ref{tab:cases} lists the cases, including hybrid TLS, other post-quantum groups, deployment, signatures, negative, and SSH. In addition to positive and negative cases, the lab includes
less common configurations (NIST-curve, CNSA-style and pure ML-KEM groups), behavior that depends
on preferences rather than support (HRR), a post-quantum certificate chain, a server using default
library settings, a CDN-style edge in front of a TLS~1.2 origin, and an MQTT
broker as an example of Internet of Things (IoT) and operational technology (OT) traffic. All
servers run on Debian~13 with OpenSSL~3.5 and OpenSSH~10.

\subsection{Ground Truth and Reference Checker}
For each TLS case, the lab records eight properties. Three describe protocol support: whether the server accepts TLS~1.3, TLS~1.2, and X25519MLKEM768. Three describe post-quantum behavior: which post-quantum groups the server accepts, whether key exchange can be post-quantum at all, and whether the server forces an HRR to the hybrid group. The last two cover compatibility and authentication: whether a client without post-quantum groups can still connect, and which signature family the certificate uses. For each SSH case, it records whether ML-KEM, NTRU Prime, or any post-quantum method is offered. This gives 108 property-level comparisons for the 16 cases, i.e., the 12 TLS-based cases with eight properties each and the four SSH cases with three each. Several properties are related; e.g., the list of accepted groups determines whether or not any post-quantum group is accepted. Each report is created separately due to having different operational questions. A reference checker utilizing only the OpenSSL command line and a parser for the SSH key-exchange message generates all 108 values on the running lab. This also confirms that the services behave as configured.

\subsection{Tools and Scoring}
This study evaluates two groups of tools: (1) general TLS and SSH auditors that operators already use (testssl.sh, sslyze, sslscan, the nmap scripts and ssh-audit), and (2) newer tools written for post-quantum readiness (pqcscan, pqaudit and qprobe). Each answer is scored as correct, wrong, or
not answered. Accuracy is the share of a tool's correct answers, and coverage is defined as the share
of applicable questions that the tool answers. The tools cover different protocols and
properties; e.g., ssh-audit is scored on 12 SSH questions and sslscan on 96 TLS
questions. Both measures describe each tool within its own scope and are not a ranking.

Each adapter reads the tool's machine-readable output (e.g., JSON or XML) and maps it to the lab's properties. When a tool reports the detected groups, any group absent from the list is considered unsupported. Support for post-quantum groups and the specific hybrid group is determined from this list. Tools that test individual handshakes answer only the questions that can be determined from those handshakes. Properties not reported by a tool, as well as those associated with failed runs or unreadable outputs, are counted as unanswered rather than incorrect. Each result file stores the relevant tool output alongside its answers, allowing incorrect answers to be traced back to the original output.

\section{What the Scanners Report}

\begin{figure*}[t]
\centering
\includegraphics[width=0.85\textwidth]{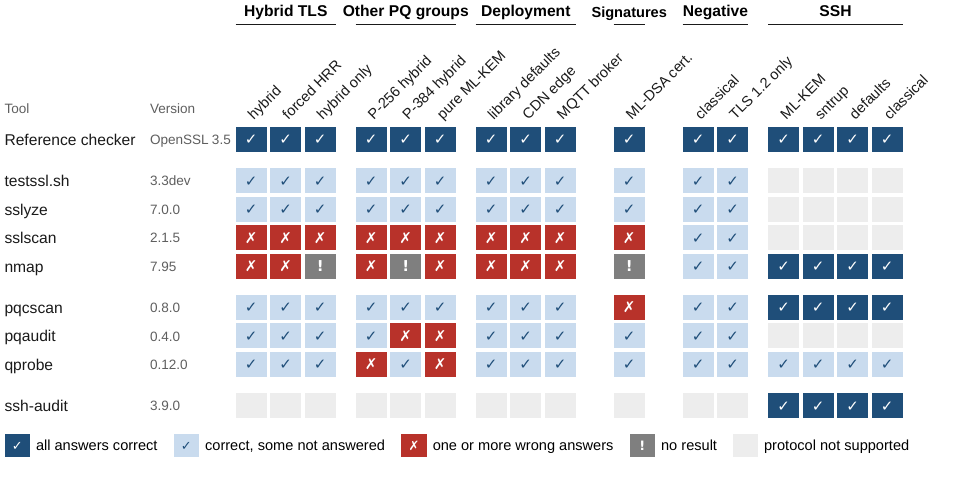}
\caption{Results of each tool on each lab case.}
\label{fig:matrix}
\end{figure*}

\begin{figure}[t]
\centering
\includegraphics{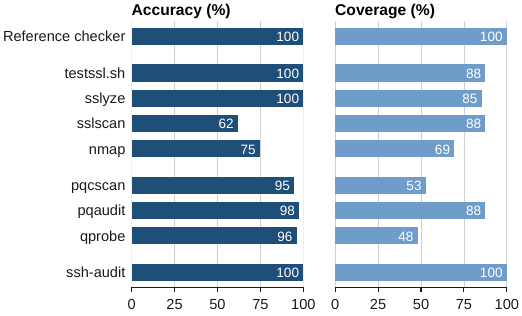}
\caption{Accuracy (share of a tool's answers that are correct) and coverage (share of applicable
questions answered), each within the tool's own scope.}
\label{fig:acccov}
\end{figure}

Figures~\ref{fig:matrix} and~\ref{fig:acccov} illustrate results in terms of fully and partially correct answers or incorrect answers, and accuracy and coverage. In Fig.~\ref{fig:matrix}, a dark cell refers to the tool answered every question correctly, while a light cell refers to the tool answered correctly but some questions left unanswered, and a red cell means that at least one answered wrong. The general-purpose auditors failed in one of two ways: they either did not recognize post-quantum groups and answered wrongly, or they returned no result at all for any post-quantum TLS server. In Fig.~\ref{fig:acccov}, accuracy refers to the share of a tool's answers that are correct, while coverage refers to the share of applicable questions it answered. Among the third-party tools, ssh-audit is the only one that reaches 100\% in both accuracy and coverage. sslscan has the lowest accuracy (62\%), and qprobe has the lowest coverage (48\%).


\subsection{Coverage of Key-Exchange Groups}
Both tools, testssl.sh and sslyze~7.0, test all groups known to them and correctly answer all reported properties, achieving coverage of 88\% and 85\%, respectively. Both identified the NIST-curve hybrid and pure ML-KEM configurations. In a recent study, sslyze did not detect ML-KEM
because the cryptographic library it bundles predates the algorithm~\cite{nothingbreaks}. The nmap
ssl-enum-ciphers script~7.95 and sslscan~2.1.5, the versions packaged in Debian~13, did not report
a post-quantum group on any server, although the sslscan build was linked against OpenSSL~3.5.
Only 62\% of the answers given by sslscan were correct. In the same study, the newer sslscan~2.2.2 named
X25519MLKEM768 and the nmap~7.99 script named the negotiated group~\cite{nothingbreaks}. 


\subsection{Tests Limited to One Hybrid Group}
The tools written for post-quantum readiness mainly check whether the server accepts the hybrid
group X25519MLKEM768. The qprobe tool incorrectly classified the P-256 hybrid and pure ML-KEM servers as using classical key exchange, while pqaudit, with its default profile, similarly misclassified the P-384 hybrid and pure ML-KEM servers. These results may lead organizations that use NIST-curve hybrid or pure ML-KEM groups, for example under CNSA~2.0 or FIPS profiles, to underestimate their migration progress.

\subsection{Effect of ML-DSA Certificates on Assessment Results}
The ML-DSA certificate confused several tools. The pqcscan tool reported that there is no post-quantum support, although the server negotiates X25519MLKEM768. However, the tool gave the server a readiness score of 100 and reported no findings. The nmap tool did not create any output, while sslscan reported TLS~1.3. is not supported by the server.  According to the results, the lack of ML-DSA support also directly affects key exchange testing. Consequently, migration to post-quantum signatures may prevent these tools from detecting post-quantum key exchange.



\subsection{Ambiguous Negative Results}
Tools that test only classical TLS~1.3 handshakes cannot distinguish between servers that support only TLS~1.2 and those that support only hybrid key exchange groups, because both reject classical TLS~1.3 handshakes. Most tools also do not separate "tested and not found" from "could not be tested", and misclassification has also been reported for probing tools that parse the output of command-line TLS clients. Even when the answers are correct, overall grades and policy checks often do not change with post-quantum support~\cite{nothingbreaks}. Finally, five of the seven third-party TLS tools reported the CDN edge correctly as hybrid. The external assessment provided information about the CDN edge only.

\section{Clients and Migration}
\begin{figure}[t]
\centering
\includegraphics[width=0.45\textwidth]{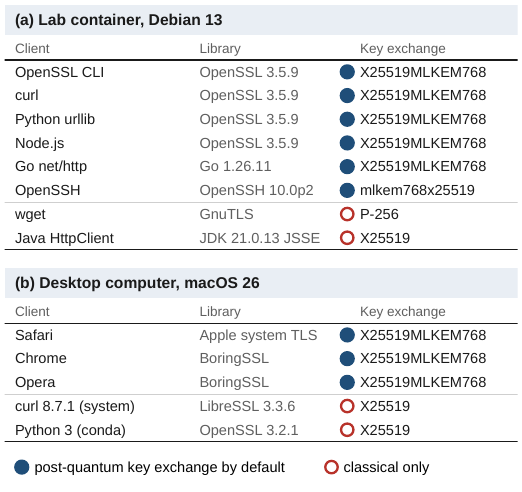}
\caption{Key exchange negotiated by client software with its default settings against a server
that accepts all common groups: (a) client stacks in the lab container, (b) clients on a desktop
computer running macOS~26. Filled circle: post-quantum; open circle: classical.}
\label{fig:clients}
\end{figure}

\subsection{Effect of Library Defaults}
Neither the nginx server with default settings nor the Mosquitto MQTT broker configures a key-exchange group. Even so, both negotiated X25519MLKEM768 and forced an HRR to it, simply because that is what OpenSSL~3.5 does by default. Similarly, the SSH server with distribution defaults offered ML-KEM first. This matters for inventories built from configuration files. This is because they would show no post-quantum setting, even though the servers negotiate post-quantum key exchange.


\subsection{Client Compatibility}
A server can only use a post-quantum group that the client offers. Figure~\ref{fig:clients}(a) shows how the client stacks in the lab behave with their default settings. Most clients used post-quantum key exchange out of the box. The current default PQC supports a variety of toolchains with negotiated groups, such as OpenSSL 3.5-based tools and Go 1.26- X25519MLKEM768 (TLS 1.3), OpenSSH 10.0 - mlkem768x25519-sha256 (SSH) and Java 21 -  X25519 (TLS 1.3).  Two programs on the same system can also negotiate different key exchanges due to using different TLS libraries.


Figure~\ref{fig:clients}(b) shows clients on one desktop computer running macOS~26, measured with the lab's observer (Section~VI). Safari, Chrome and Opera negotiated X25519MLKEM768. The curl program supplied with the operating system, which is linked against LibreSSL~3.3.6, and a Python installation from a common scientific distribution, linked against OpenSSL~3.2.1, negotiated X25519. On the same computer and against the same server, the three browsers negotiated hybrid key exchange, whereas curl and Python negotiated X25519. Post-quantum support varies between programs on one operating system. 

Client defaults also determine the cost of a strict policy for servers and clients. As shown in Figure~\ref{fig:clients}, a server restricted to hybrid key exchange would reject the clients, which do not offer a hybrid group. The lab's MQTT broker supported hybrid key exchange with its default settings; compatibility with IoT  (Internet of Things) and OT (Operational Technology) field devices and their embedded TLS libraries requires further investigation.
\section{System Checking and Inventory Completeness}
\subsection{System Checking }
As mentioned earlier, the same lab can address the four questions to be able to assess PQC migration for the organization's own systems without scanning production networks. In this approach, a script takes several files, including nginx, sshd, or Mosquitto configuration files. It keeps only the settings related to the handshake and runs them as a temporary lab case. An nginx configuration copied from a widely used hardening guide offered TLS~1.3 without a post-quantum group. This is because its explicit group list leaves the hybrid out, and adding X25519MLKEM768 to the list would make the server hybrid while classical clients could still connect. An older Kyber configuration using X25519Kyber768Draft00 prevented nginx from starting with OpenSSL 3.5. For clients, the lab exposes a TLS and an SSH observer that logs which groups a browser, script, service, or device offered and which one it negotiated, as in Figure~\ref{fig:clients}(b). This shows which clients would fail under a hybrid-only policy before it is enforced.



\subsection{Inventory Completeness}

\begin{figure}[t]
\centering
\includegraphics[width=0.45\textwidth]{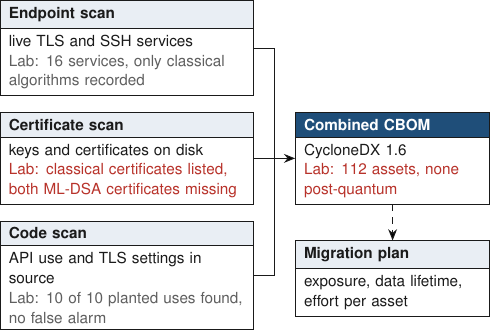}
\caption{Inventory pipeline and its result in the lab.}
\label{fig:cbom}
\end{figure}

Cryptographic discovery covers several sources, including network services, certificates, and application code~\cite{nist180038b}. Network assessments provide limited information about application code and stored keys, and planning also needs the cryptography inside applications, configuration files, and key stores, which a CBOM records. The lab includes source files in Python, Java, Go, and JavaScript with planted RSA, ECDSA, ECDH, and Diffie-Hellman use, a TLS configuration limited to classical groups, and code that is already post-quantum safe (AES-256-GCM, SHA-3 and the ML-KEM package of Go). The code scanner we tested found all ten planted uses and reported nothing in the post-quantum-safe code.

Figure~\ref{fig:cbom} illustrates the pipeline, consisting of an endpoint scanner, a certificate scanner and a code scanner ~\cite{cyclonedx}. Endpoint, certificate, and code scanners each cover a different part of the cryptography in use; their CBOMs are merged into one CycloneDX~1.6 CBOM. Each source contributes assets; most of the vulnerable uses in the code never appear in a network scan, and the endpoint scan finds services whose source code is not available. The merged CBOM held 112 assets: 66 algorithm entries, 17 certificates and 29 other items such as public keys. Although 13 of the 16 scanned services accept post-quantum key exchange, none of the 66 algorithm entries was post-quantum. The endpoint scanner recorded only classical algorithms, and the certificate scanner listed every classical certificate of the lab but omitted both ML-DSA certificates, the server certificate and its certification authority, without reporting an error.

These omissions occurred in the discovery tools evaluated in this study. CycloneDX~1.6 can describe post-quantum algorithms, including key encapsulation mechanisms and their NIST security levels. The results also show a limitation regarding configuration-based discovery. When a library update enables hybrid key exchange, the server configuration file stays unchanged; comparing inventory records with observed connections can reveal the change.

\section{Recommendations and Limitations}

\subsection{Recommendations}
\begin{itemize}
    \item {Operators:} It is recommended to use at least two tools to (1) run tests on every post-quantum group and (2) record the version of each. Repeat the assessment whenever cryptographic libraries, certificates, or server configurations change. Record the intended post-quantum configuration explicitly, even where library defaults already provide it. Check client compatibility before introducing a hybrid-only policy. For services behind CDNs or load balancers, include the connection to the origin server in the assessment. Compare the results with configuration records and cryptographic inventories.
\item {Tool Developers:} Offer all supported hybrid and pure ML-KEM groups. Test key exchange separately from certificate verification to ensure that ML-DSA certificates do not affect the results. Report HRR behavior, distinguish "not supported" from "not tested'', and let post-quantum status affect grades and policy results. Inventory tools should parse ML-DSA certificates, report an error for any object they cannot parse instead of skipping it, and include post-quantum assets in CBOMs.
\item {Standards Bodies and Regulators:} Roadmaps typically ask organizations to report their migration status. Common assessment criteria would make migration reports easier to compare for tools and organizations. They could include supported key-exchange groups, certificate algorithms, client compatibility, and inventory contents, checked against open reference testbeds.
\end{itemize}

\subsection{Limitations}
In this study, the experiments were performed on one Debian~13 environment and one macOS computer. The tool results describe the versions listed in Fig.~\ref{fig:matrix}. The study did not examine middleboxes, load-balancer behavior, or large production networks. The accuracy results depend on how the adapters interpret tool output. When a tool returns a list of supported groups, an omitted group is treated as unsupported. Therefore, incomplete lists increase the error count, even if the tool does not explicitly identify those groups as unsupported. The testbed covers configurations supported by OpenSSL 3.5 and OpenSSH 10. Composite certificates, IKEv2, QUIC, and resource-constrained IoT devices are outside the scope of this study.

\section{Conclusion}
The experiments performed in this study indicated that support for post-quantum key exchange can be difficult to establish from assessment reports alone. The eight tools differed in the properties they reported and in the key-exchange groups they recognized. The experiment on inventory provided a similar result, i.e., 13 of the 16 services supported post-quantum key exchange, but the merged CBOM contained no post-quantum algorithm. Different applications running on the same computer also negotiated different key-exchange algorithms. The findings indicated that comparing assessment reports and inventory records is essential for organizations when evaluating their PQC migration progress. The PQC Readiness Lab allows these experiments to be repeated as tools and cryptographic libraries change.


\bibliographystyle{IEEEtran}
\bibliography{refs}

\begin{IEEEbiographynophoto}{Ferhat \"Ozgur Catak}
(Senior Member, IEEE) is a Full Professor of Cyber Security at the University of Stavanger,
Norway. His research covers trustworthy AI, post-quantum and quantum-enhanced security, and secure
communication systems. He chairs the IEEE Norway Communications Society chapter.
\end{IEEEbiographynophoto}

\begin{IEEEbiographynophoto}{Murat Kuzlu}
(Senior Member, IEEE) is an Associate Professor in the Department of 
Engineering Technology at Old Dominion University, USA.  His research interests include artificial intelligence, trustworthy AI, quantum information, and next-generation communication networks.
\end{IEEEbiographynophoto}

\end{document}